---

# ESR Measurement Accuracy in EDL Supercapacitors: RC Approximation and Method-Dependent Effects

Mauro Zucca[1], Mattia Bazzani[2], Helko van den Brom[3], Bengü Getiren Sevinç[4], Aldo Girimonte[2], Melika Hassanzadeh[1], René Kalbitz[5], Daniela Istrate[6], Houda Yahyaoui[6], Wei Zhao[3], and Gert Rietveld[4]

1. Istituto Nazionale di Ricerca Metrologica (INRiM), 10135 Turin, Italy
2. Novac srl, 41122 Modena, Italy
3. VSL National Metrology Institute, 2629 JA Delft, Netherlands
4. University of Twente, 7522 NB Enschede, Netherlands
5. Würth Elektronik eiSos, 12489 Berlin, Germany
6. LNE - Laboratoire national de métrologie et d'essais, 75015 Paris, France

**Abstract**— Reliable measurement of equivalent series resistance (ESR) is essential for the characterization and use of Electric Double-Layer Capacitors (EDLCs). This study examines ESR measurement accuracy from an electrical engineering and metrological perspective. Time-domain ESR estimates obtained from the voltage change across a current transition are compared with RC-corrected estimates that account for the capacitive voltage change accumulated during the transition. This comparison quantifies the effect of neglecting the capacitive contribution under the adopted RC model. The effects of instrumentation, sampling time and four-terminal Kelvin connections, including terminal handling, are also discussed. ESR determined by Electrochemical Impedance Spectroscopy (EIS) is examined using the Havriliak–Negami (HN) model. For the device investigated, the HN model provides a better fit to the measured impedance magnitude than a simple series RLC model. Finally, the ESR determination by EIS and its dependence on the supercapacitor’s (SC) State of Charge (SoC) is highlighted.

The results quantify the order of magnitude of the deviation associated with neglecting the capacitive contribution and show how practical measurement factors affect ESR accuracy and repeatability. The findings provide guidance for obtaining and interpreting reliable ESR measurements of SCs.

## I. INTRODUCTION

Equivalent Series Resistance (ESR) is a key parameter of electric double-layer capacitors (EDLCs), as it affects their voltage drop, power capability and energy losses. It is commonly reported by manufacturers alongside the capacitance, although its value depends on the measurement method and conditions. ESR is also relevant to device design because it reflects contributions associated with the current collectors, electrode structure and electrolyte, including ionic transport through porous electrodes [1], [2]. Accordingly, in general the electrical response of an EDLC cannot be represented over the full time and frequency ranges by a single ohmic resistance in series with an ideal capacitance. Distributed transport and relaxation processes give rise to frequency-dependent impedance and time-dependent voltage responses [3], [4].

ESR can be estimated using Electrochemical Impedance Spectroscopy (EIS) and galvanostatic time-domain methods, including constant-current charge–discharge and current-interruption or pulse measurements [1], [5]. In EIS, the impedance is measured as a function of frequency, and the resistance assigned to ESR depends on the selected frequency range and on how the spectrum is interpreted. In time-domain methods, the voltage response following a current transition includes an initial change, $\Delta U$, often used to estimate a resistance through Ohm’s law, together with subsequent dynamics that may occur over different time scales. The resulting estimate therefore depends on the current transition, measurement bandwidth and sampling, as well as on the definition used to extract ESR. Care is required when interpreting ΔU: its relation to ESR depends on the current step and on the adopted measurement procedure [1], [5]. Practical factors can further affect the measurement accuracy and repeatability. Instrument bandwidth, sampling interval and synchronization with the current transition all influence the measured voltage response. In low-resistance measurements, the terminal and Kelvin-sensing configuration, contact conditions and lead routing can also contribute to the result. Temperature affects ionic and electronic transport, while mechanical pressure may alter internal or external contact resistances [6]. These influences should therefore be controlled or reported when comparing ESR values. Measurement-related effects, such as sampling and discharge-current dependence, have also been reported for supercapacitor (SC) banks [5].

A simple RC equivalent circuit based on reported capacitance and ESR is useful as a compact representation for circuit calculations and component characterization. Standardized test procedures likewise define capacitance and internal-resistance measurements; however, this does not imply that a single series RC circuit fully describes the device response over all operating conditions or frequencies [7]. Although more elaborate models have been proposed to represent the dynamic and/or frequency-dependent behavior of SCs [3], [4], [8], [9], the measurement implications of using a purely RC approximation remain relevant. This study, which is an extension of the proceedings paper [10], addresses that issue by evaluating the approximation in the time and frequency domains under the measurement conditions considered.

The contribution of this study is an experimental and metrological assessment of conventional ESR measurements, with attention to the time- and frequency-dependent behavior that limits purely RC interpretation. It examines the influence of selected measurement conditions and practical factors, including terminal handling and sampling time, and quantifies the order of magnitude of the deviation associated with neglecting the capacitive contribution.

The remainder of the paper is organized as follows. Section II examines RC approximation in time-domain ESR determination. Section III discusses measurement factors, including terminal handling and sampling time. Section IV considers EIS-based ESR determination and the interpretation of the measured spectra using literature models including the Havriliak–Negami model [11]. The results show that the measured data does not follow a simple RC approximation, even when an inductance, $L$, is added at higher frequencies, and that EIS-based ESR determination is affected by the SC’s state of charge (SoC).

## II. ESR THROUGH THE *RC* DISCHARGE MODEL

### *A ESR determination by charge-discharge testing.*

To rationalize the ESR measurement procedure using time-domain methods, the following Equivalent Circuit Model (ECM) is introduced.

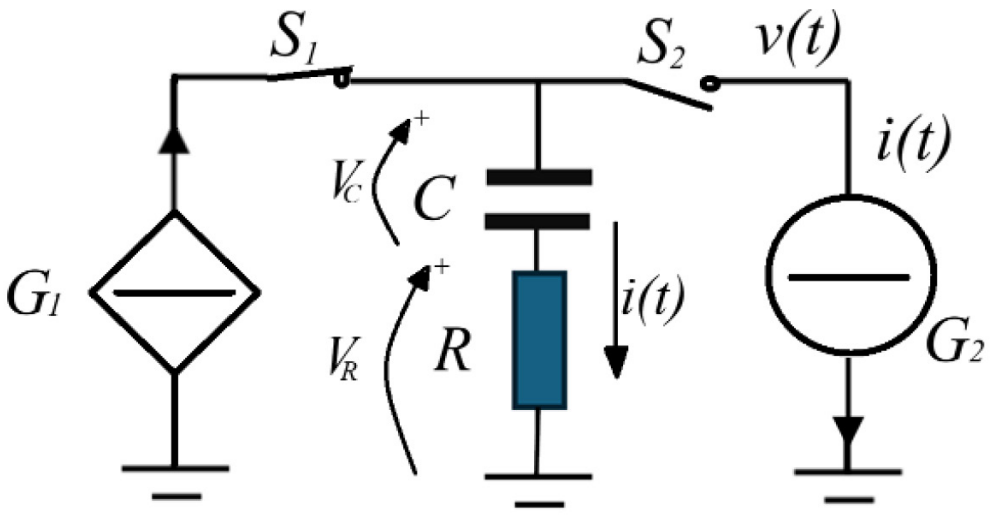

**Fig. 1.** Simple RC circuit representation of a SC charge-discharge testing. In the laboratory practice, $G_1$ and $G_2$ can be a unique two quadrant generator. The SC voltages and current use the passive sign convention.

The RC representation, originally introduced in the 1940s [12] and subsequently adopted by IEC standards [13], [14], provides the reference model for ESR measurement using the DC method. The circuit shown in Fig. 1 illustrates the standard procedure for ESR determination.

Step 1 – Charging phase. With switch $S_1$ closed and $S_2$ open, the SC is charged to its rated voltage $V_0$ by current source $G_1$. The charging process initially takes place at a constant-current $I_{\text{ch}}$, followed by a constant-voltage period, typically lasting several minutes (30 min according to IEC standards). This extended charging period is primarily required for capacitance measurement and is less critical for ESR determination. At the end of this period, the charging current is not zero but assumes a value $i_0$, commonly equal to fractions of a mA, which serves to compensate for the self-discharge which would keep the SC voltage lower, at a value $V_0^*$ slightly lower than the rated value $V_0$, or, in the case of an incomplete charge, it is a residual charging current value:

$$V_0 = V(t_0) = V_0^* + R \cdot i_0 \tag{1}$$

Step 2 – Discharging phase. Switch $S_1$ is opened and $S_2$ is closed, causing the SC to discharge at a constant-current $I_{\text{dis}}$ through current source $G_2$. Following a short transient, the incremental current $i(t)$ reaches the discharging value ($I_{\text{dis}}$ - $i_0$). If $i_m(t)$ is the measured current during discharging, the incremental current is

$$i(t) = i_m(t) - i_0 \cong I_{dis} \tag{2}$$

Both the incremental and measured currents are discharging currents and therefore negative with the adopted passive sign convention. The duration of this transient may range from a fraction of a millisecond to several milliseconds, depending on the SC size and rating, and on the current generator. After the transient, during the discharging the voltage reaches a level, which depends on the discharging time:

$$v(t_1) = V_0 + R \cdot i(t_1) + \frac{1}{C} \int_{t_0}^{t_1} i_m(\tau) \cdot d\tau \tag{3}$$

$$v(t_2) = V_0 + R \cdot i(t_2) + \frac{1}{C} \int_{t_0}^{t_2} i_m(\tau) \cdot d\tau \tag{4}$$

where $\tau$ is the current variable for time.

After the transient, the current is constant so

$$i(t_1) = i(t_2) = I_{dis} - i_0 \tag{5}$$

$$v(t_2) - v(t_1) = \frac{1}{C} \int_{t_1}^{t_2} i_m(\tau) \cdot d\tau = \frac{1}{C} \cdot (t_2 - t_1) \cdot I_{dis} \tag{6}$$

$$C = \frac{(t_2 - t_1) \cdot I_{dis}}{v(t_2) - v(t_1)} \tag{7}$$

with $I_{dis}$ being negative, $t_2 > t_1$ and $v(t_2) < v(t_1)$.

According to IEC standards [13], [14], the capacitance is determined between two voltage values, usually $v(t_1) = 0.8\,V_0$ and $v(t_2) = 0.4\,V_0$ during a full discharge at constant current.

Due to the limitations of real generators applied to a huge capacitance, the current transient from a zero (or nearly zero) value to the $I_{\text{dis}}$ value is not instantaneous, and therefore the current follows its own transient path. In a purely ohmic circuit, the voltage faithfully follows the current curve, since there is only a proportionality term between voltage and current, which is the constant resistance, as simplified in Fig. 2.

In the series RC model, the resistive voltage component follows the current variation proportionally, whereas the capacitor voltage changes according to the time integral of the measured current. The terminal voltage therefore includes both contributions during a finite-duration transition.

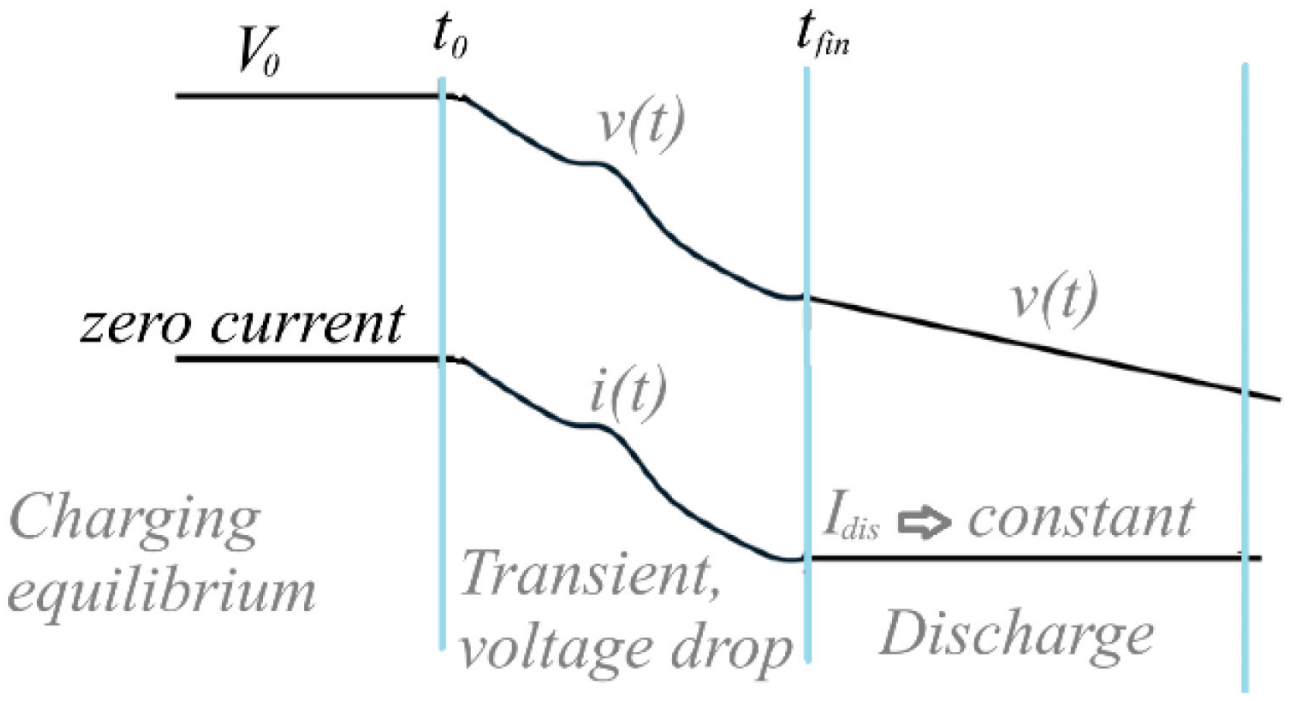

**Fig. 2.** Example of generalized (irregular) trend of the discharge beginning for real generators and ohmic behavior of the ESR.

In real measurements, the resistance $R$ is not constant, so to avoid ambiguity, the ESR estimation should take place at the end of the transient voltage drop, at $t_{\text{fin}}$, i.e. when the current reaches the value of the discharge current.

$$\text{ESR} = ESR(t_{fin}) \tag{8}$$

### ***B. Accuracy in the determination of the ESR***

The ESR accuracy estimation is driven by:

a. the instrumentation used;
b. the test repeatability;
c. the limitations of the model used;
d. the sampling frequency used.

In the following, we will attempt to establish an upper bound on the accuracy achievable in the determination of ESR, considering voltage and current measurements performed using two synchronized Fluke 8588A high-accuracy multimeters with an appropriate sampling frequency (Fluke Corp., Everett, USA). In essence, we will quantify the effects associated with the first two factors, a. and b. In the subsequent subsections, we will discuss in greater detail the limitations of the model used and the effect of the sampling frequency.

The functions of generators $G_1$ and $G_2$ are implemented in the laboratory at INRiM by a single ITECH IT6015C-80-450 two-quadrant power supply (ITECH Electronic Co., Ltd., Nanjing, China). Figure 3 illustrates the preliminary tests performed to determine $C$ according to equation (7). The test was repeated twice after a long, 30-minute constant charge and eight times after a shorter recharge. The points corresponding to the two voltage levels used for the evaluation of $C$ are highlighted in the figure. The test was performed on three EDLCs rating: 25 F, 60 F, and 100 F.

For the three considered SCs the galvanostatic charge - discharge (GCD) sequence is repeated $n$ times (10 times) and performed in four steps (Fig. 4):

1. high-current rapid charging phase up to the rated voltage;
2. sharp reduction in the charging current, resulting in a first, relatively small, voltage drop;
3. charging at an almost negligible current $i_0$, sufficient to compensate for self-discharge;
4. discharge at a constant current $I_{\text{dis}}$.

The right-hand plot in Fig. 4 shows a magnified view of the voltage drop used for ESR determination. Software developed in MATLAB identifies the point at which the current starts to increase in magnitude in the negative direction (discharge), based on both the current variation and its derivative. This point corresponds to the “green point” in the plot. The average current value before the green point is denoted as $i_0$. Using the current variation and its derivative, the same software identifies the point at which the transient ends and calculates the average discharge current after the transient, $I_{\text{dis}}$. It then precisely locates the “red point” in Fig. 4 marking the end of the transient, when the current reaches the average value $I_{\text{dis}}$.

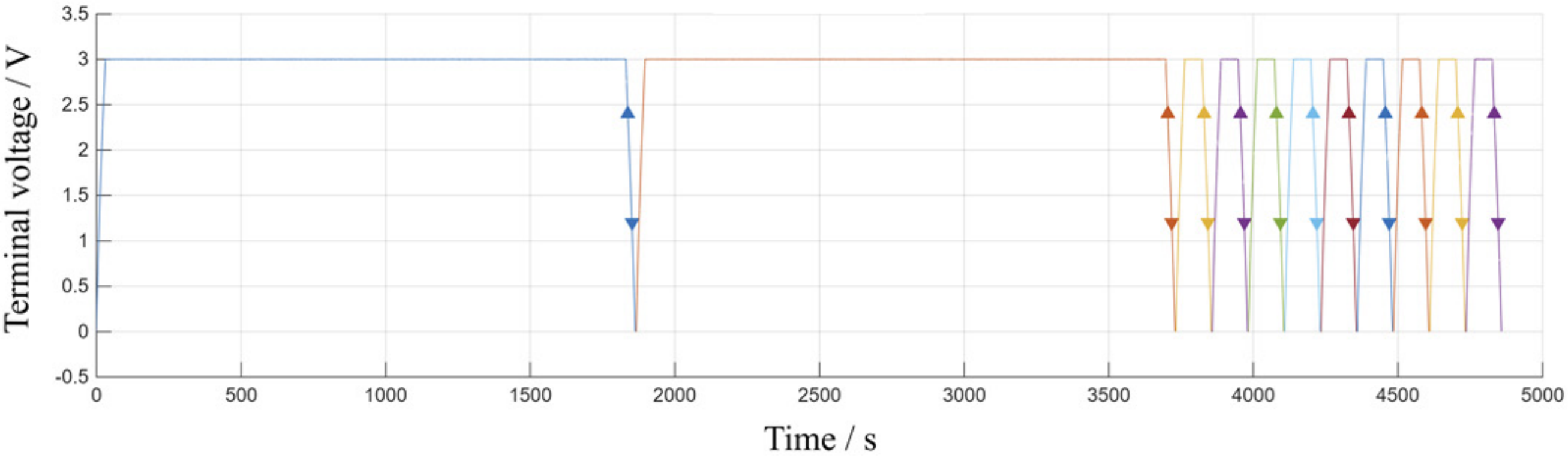

**Fig. 3.** Measured values for a 60 F SC after 10 constant-current-constant -voltage charges, the first two of which lasted 30 minutes, followed by constant-current discharges. The upward triangles indicate the points where the voltage reaches 80 % of the rated voltage $V_0$ (3 V in this case), the downward triangles where 40 % of $V_0$ is reached. The capacitance is calculated as the ratio between the product of the discharge current and the corresponding time interval and the voltage interval between the two points, according to equation (7). The SC discharge is slow (seconds, tens of seconds, or minutes, depending on the size of the SC and the discharge current) and is almost linear. In this case, even loose sampling does not lead to significant errors: in the reported measurements, sampling was 2 ms. One or two milliseconds are typical values for galvanostat-potentiostats often used for these applications.

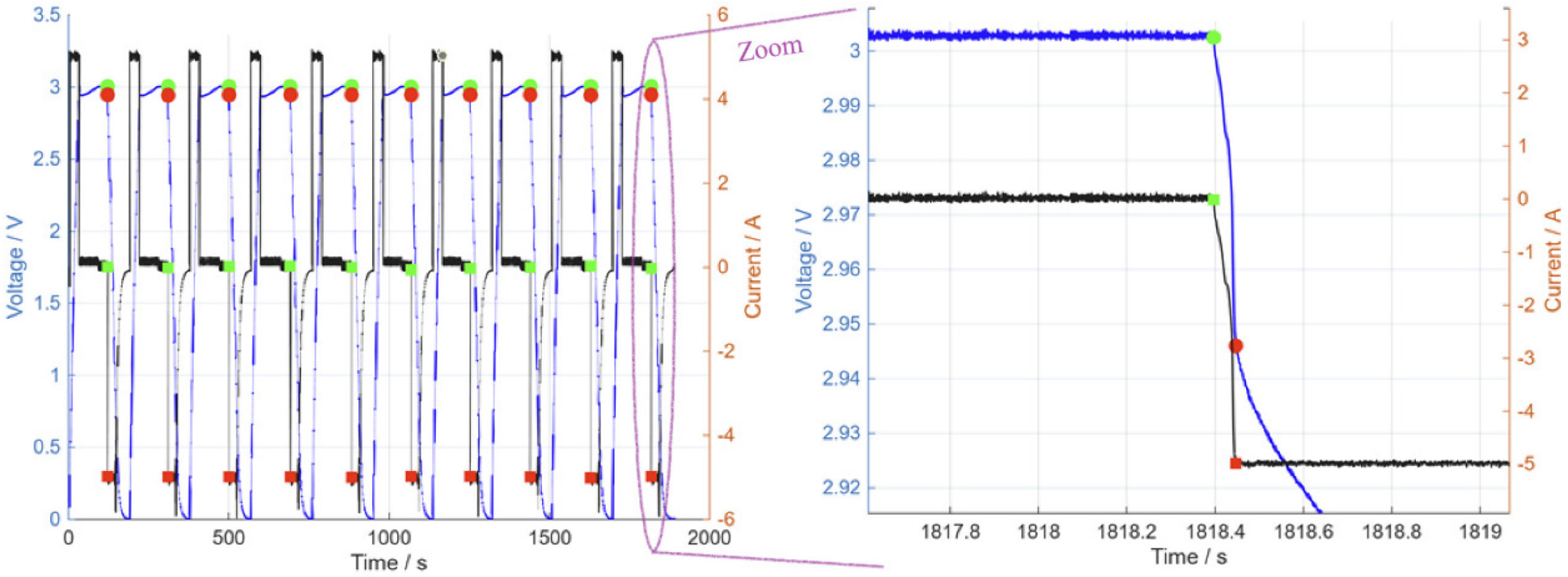

**Fig. 4.** ESR measurement for the same 60 F SC shown in Fig. 3. The left-hand plot shows ten repeated charge–discharge cycles. The voltage is represented by the blue line and the current by the black line. The charge–discharge sequence is performed at INRiM in four steps using a two-quadrant ITECH power supply.

At the instant corresponding to the green point marking the beginning of the transient and the red point marking its end, the corresponding SC terminal voltages, $V_0$ and $V_{\text{fin}}$, respectively, are recorded. For more details concerning starting and ending point detection see the Appendix. The conventional ESR for each cycle ($i$) is computed as

$$\text{ESR}_{conv}\,(i) = \frac{V_0(i) - V_{fin}(i)}{i_0(i) - I_m(i)} \tag{9}$$

In (9), $i_0(i)$ and $I_m(i)$ denote the measured current samples at the selected start and stop points of cycle $i$, respectively. The reference mean currents are used only to identify these points. From the measurements the average value $\overline{\text{ESR}}$ the standard deviation $\sigma_{ESR}$ and the relative Type A uncertainty $u_{A_ESR} = \frac{\sigma_{ESR}}{\sqrt{n}}$ and $u_{r,A_ESR} = \frac{\sigma_{ESR}}{\sqrt{n\,|\overline{ESR}|}}$ have been computed for the considered SCs. Similarly, type B instrumental uncertainties were evaluated, considering the instrumentation specification and calibration data and the current and voltage ranges used. Type A and B uncertainties were composed according to the root-sum-of-squares combination. For all three SCs considered the combined Type A and Type B relative uncertainty was found to be below 2.5 mΩ/Ω, with Type A uncertainty, due to repeatability, being the dominant contribution and reaching a maximum value of 1.3 mΩ/Ω. The uncertainty associated with instrumental and repeatability contributions will then need to be combined with the other uncertainty sources discussed in the following sections.

## C. The SC RC model approximation

It should be emphasized that the approach presented in the previous section relies on a simplification: the ESR is represented by an ohmic resistance in a RC model. In fact, adopting such a model entails approximation, since the ESR also has a component, whose nature differs from that of ohmic dissipation, as will be discussed later.

To quantify the effect of neglecting the capacitive voltage change during the current transition, we consider as input quantities the measured voltage $v(t)$, the measured current $i(t)$, and the capacitance $C$ calculated from the measurements, according to (7). It is possible to evaluate the voltage on ESR versus time, during the transition period, and therefore evaluate the instantaneous value of the RC-corrected resistance estimate $\text{ESR}_{RC}$. For this, equation (3), starting from the discharge onset time $t_0$, is rewritten as follows:

$$\text{ESR}_{RC}(t) = \frac{v(t) - V_0 - \frac{1}{C}\int_{t_0}^{t} i_m(\tau) \cdot d\tau}{i(t)} \tag{10}$$

The ESR versus time, estimated according to current practice, called conventional ESR in the following, is obtained in accordance with (9) as

$$\text{ESR}_{conv}(t) = \frac{v(t) - V_0}{i(\text{t})} \tag{11}$$

From (10) and (11) it turns out that

$$\text{ESR}_{conv}(t) - \text{ESR}_{RC}(t) = \frac{\int_{t_0}^{t} i_m(\tau) \cdot d\tau}{C \cdot i(t)} > 0 \tag{12}$$

The difference is positive when both the incremental current and the net charge integral over the selected interval are negative, which is experimentally verified for the voltage drop. So, (12) shows that the conventional $ESR_{conv}$ estimate is greater than the $ESR_{RC}$ estimate.

At time $t_{\text{fin}}$, that is, at the end of the transient, the mean values of the conventional ESR ($\overline{\text{ESR}_{conv}}$) estimated for three SCs of 25 F, 60 F, and 100 F are as follows: 21.42 mΩ, 11.55 mΩ and 9.32 mΩ, respectively. This average was estimated based on measurement cycles. Figure 5 shows the normalized values of $\text{ESR}_{conv}$ and $\text{ESR}_{RC}$, referenced to the average values. As can be observed, and in accordance with (12), the $\text{ESR}_{RC}$ values are consistently lower than the $\text{ESR}_{conv}$ values. It should also be noted that the difference between $\text{ESR}_{conv}$ and $\text{ESR}_{RC}$ decreases as capacitance increases. In fact, the difference in (12) is inversely proportional to the capacitance. This term also depends on the discharge current, which generally increases with capacitance, but a compensating effect occurs, since it appears in both the numerator and the denominator. Finally, it depends on the duration of the transient, ($t_{\text{fin}}$ - $t_0$). In the case study, while the charge and discharge durations differ significantly among the three considered SCs, the voltage drop transients have the same order of magnitude. However, this parameter may depend on the generator dynamics, as discussed in Section III.B. Therefore, the result in this study that $\text{ESR}_{conv}$ and $\text{ESR}_{RC}$ tend to converge as the capacitance increases is a finding that requires verification through further experimental campaigns conducted in different laboratories.

Figure 5 also reports the relative percentages of variation with respect to the mean $\overline{\text{ESR}_{conv}}$, calculated for each SCs as:

$$\Delta_{\text{ESR}}\% = 100\ \frac{\overline{\text{ESR}_{conv}} - \overline{\text{ESR}_{RC}}}{\overline{\text{ESR}_{conv}}} \tag{13}$$

where $\overline{\mathrm{ESR}_{conv}}$ and $\overline{\mathrm{ESR}_{RC}}$ are the mean values. As can be seen from the diagram, the mean percentage difference $\overline{\Delta_{\mathrm{ESR}}\%}$ is 1.48 % for the 100 F SC, 2.84 % for the 60 F SC, and 6.39 % for the 25 F SC.

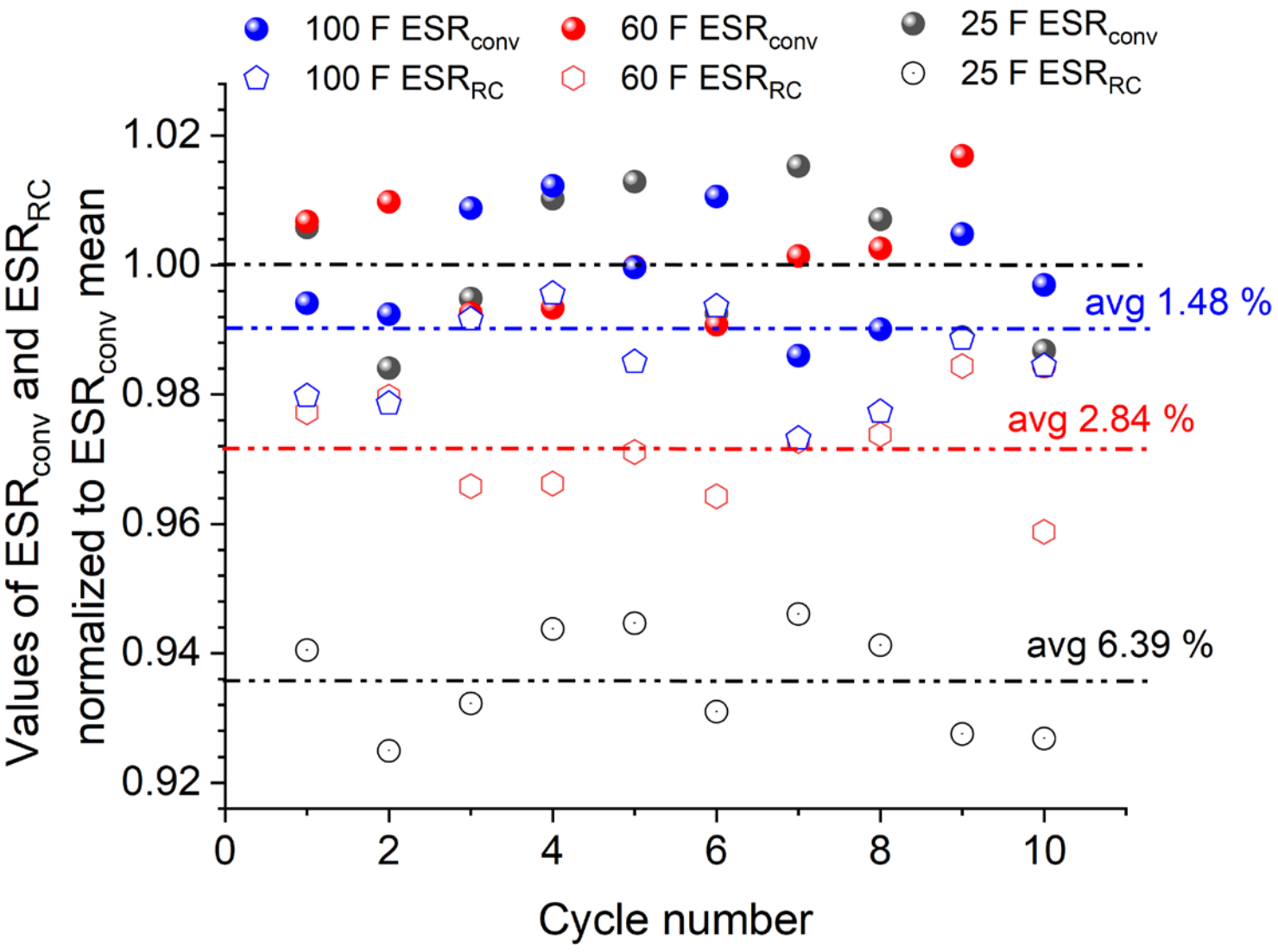

**Fig. 5.** Measured ESR values over ten subsequent measurement cycles, normalized to the average $\overline{\mathrm{ESR}_{conv}}$ for each SC. Relative percentage variations of conventional $\overline{\mathrm{ESR}_{conv}}$ (11) compared to the RC - corrected $\overline{\mathrm{ESR}_{RC}}$ estimate (10) are also reported.

It is worth highlighting that the conventional ESR can be determined with good repeatability and accuracy provided that all influencing parameters are kept under control. These parameters, which will be discussed shortly, include, for example, temperature, connections, shielding, and sampling. However, determining the ESR through the initial discharging voltage drop and neglecting the capacitive contribution inherently introduces a deviation in the ESR value that could be one or two orders of magnitude greater than the instrumentation accuracy with which the ESR is determined.

## ***D Some considerations about the RC approximation***

The correction discussed above accounts for the capacitive voltage change within the series RC model. A separate issue is whether this model adequately represents the response of a real SC, whose porous electrodes introduce distributed transport and relaxation processes

There are models in the literature that overcome this limitation. Here, we will limit ourselves to citing a few without, however, analyzing the accuracy and method of determining ESR, which requires a dedicated study for each model. The porous interfaces can be modelled as a parallel network of RC units [15], [16], [17]. A network consisting of $n$ units, is shown in Fig. 6.

Within each branch, $R_n$ represents the resistance associated with charge transport inside the pore, while $C_n$ represents the electric-double-layer capacitance at the pore interface.

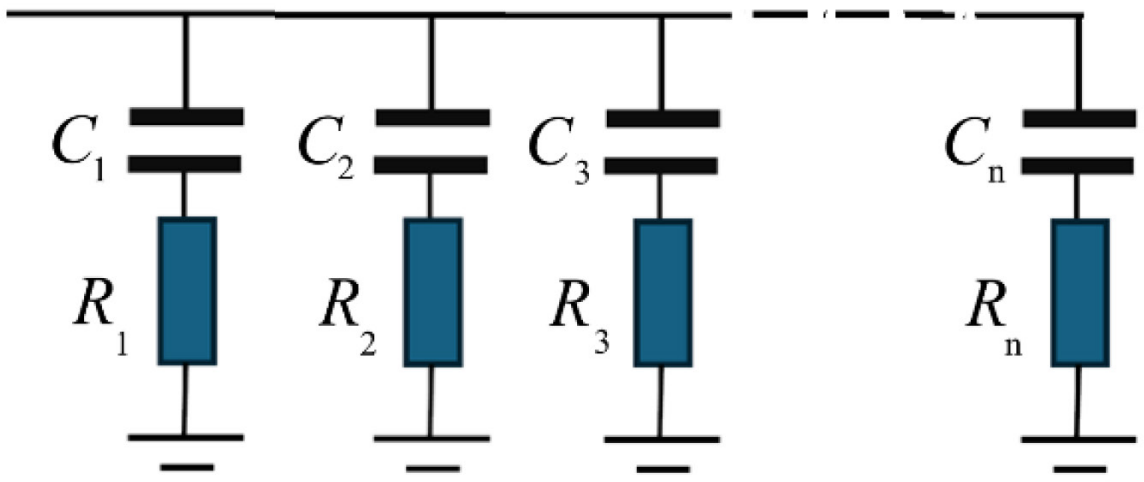

**Fig. 6.** Porous interfaces are represented by a parallel network of series RC units. The size of the network, with total $n$ units, represents the total of effective relaxation processes or classes of ionic transport pathways in the porous electrode for a given electrode area A. Each branch represents an effective relaxation process by a time constant $\tau_n = R_n \cdot C_n$.

At short measurement times ($t_{obs} \ll \min(R_n \cdot C_n)$), the current-voltage response is governed mainly by the effective parallel resistance of the branches. Therefore, the voltage step at the beginning of a charge/discharge test can be used to estimate the effective ESR as $(\sum_{n=1}^{N} R_n^{-1})^{-1}$. At long measurement times ($t_{obs} \gg \max(R_n \cdot C_n)$), the capacitive contribution dominates. The effective capacitance should therefore be determined from current-time or voltage-time data at sufficiently long times, when the influence of ESR becomes negligible, as done in equation (7) since when the voltage reaches 80 % of the rated voltage, we are quite far from the transient. Increasing the number of active pores, or equivalently the effective electrode area, decreases the ESR and increases the total capacitance.

In conclusion, using the initial discharge transient to estimate the ESR and the longer time measurements to determine the effective capacitance, as anticipated in the previous section and as also followed by the standards, is correct. However, according to the parallel network model, a simple RC model is not sufficient to describe this complex behavior.

## III. ESR INFLUENCING PARAMETERS

### *A. Generation in time domain methods*

In DC ESR measurements, the instantaneous voltage drop $\Delta U$ observed immediately after applying a current step is evaluated. This voltage drop is primarily related to the sum of the dissipative processes of the SC and is therefore interpreted as a real resistance, that can be correlated to the ESR measured via EIS at a specific frequency. The measurement is influenced by factors such as the finite rise time of the current step, the bandwidth and sampling time of the measurement system, and the influence of diffusion bias within the SC. The result of the measurement analysis strongly depends on the time scale of the transient voltage selected in the galvanostatic DC tests.

A limited sampling time becomes a major issue when determining the SC ESR using DC methods. As data acquisition rates increase, the time resolution in the transition from rated voltage to constant current discharge improves, resulting in an apparent decrease in the measured ESR up to convergence. Furthermore, the intrinsic limitations of the acquisition systems and of the electrical voltage or current controls strongly influence the results.

The voltage drop $\Delta U$ appears during galvanostatic DC tests when the current ceases or reverses, or when the discharge current begins after a constant voltage charge and typically lasts only a few milliseconds. However, even if the sampling time is sufficient, current reversal may not occur instantaneously or uniformly. This behavior is shown in Fig. 7: although the GCD test appears to be properly executed, closer inspection of the transient during current reversal reveals a reduction in sampling density and a delay in the current reversal at the zero crossing. These effects negatively affect the measurement accuracy.

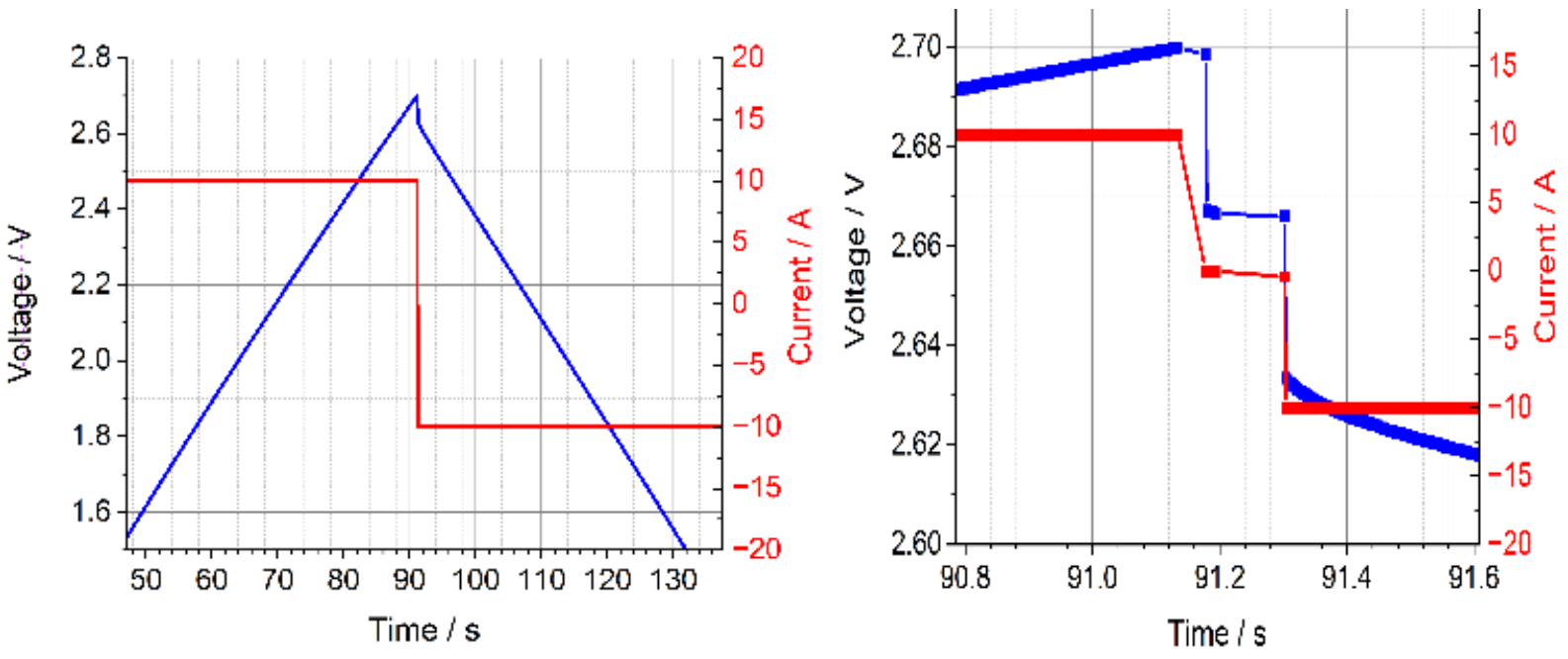

**Fig. 7.** GCD test performed on a 400 F SC with a BCS 815 device. On the right: zoom on the charging/discharging peak, showing the inadequate timing of the instrument.

However, the onset and termination of the current step coincide with the onset and termination of the voltage change $\Delta U$ so that Ohm’s law can still be applied:

$$\mathrm{ESR} = \Delta U/(2 \cdot I) \tag{14}$$

### ***B. Instrumentation dynamic response and sampling time***

In the configuration shown in Fig. 1, various types of instrumentation can be used, such as two-quadrant controlled generators paired with external measurement systems, or Source and Measurement Units (SMUs) that handle both the charging and measurement of the SC, operating in "source" mode during charging and "sink" mode (acting as an electronic load) during discharging. In this latter case voltage and current are recorded using the instrument's internal sampling functions.

In both setups, finite transition times, overshoot phenomena, and settling times can alter the waveforms used to determine these variations. Insufficient acquisition bandwidth or temporal resolution can further distort the recorded response, while a temporal misalignment between voltage and current samples can introduce additional error into the $\Delta U/\Delta I$ ratio. These effects are particularly significant for low-ESR SCs, where even a small absolute error in $\Delta U$ can translate into a substantial relative error in the ESR value.

Since an abrupt transition from "source" to "sink" mode should be avoided, it is best to begin from a constant-voltage charge state, where the current generated is nearly zero. Upon discharge, a current step, and a corresponding voltage transient, is inevitably generated, from which the ESR is determined. The dynamic response of the generation and measurement system and the sampling time can influence the ESR determination.

### **Two-quadrant generator paired with synchronized multimeters**

At INRiM, the ESR measurement for two SCs, one rated at 25 F and the other at 60 F, was performed using an ITECH IT6015C-80-450 two-quadrant generator paired with two Fluke 8588A multimeters synchronized by a 1 MHz clock; one multimeter was dedicated to current measurement, the other to voltage measurement. The ESR measurement was repeated by sampling voltage and current at a Sampling Frequency (SF) of 200 Hz, 333 Hz, 1 kHz, 2 kHz, 5 kHz, 10 kHz, 13.3 kHz, and 20 kHz, corresponding to sampling intervals of 5 ms, 3 ms, 1 ms, 500 µs, 200 µs, 100 µs, 75 µs, and 50 µs.

Figure 8 shows the behavior of a 25 F SC. Two different SFs are utilized: 1 kHz and 10 kHz. The process is triggered by the current derivative, and the transient is considered complete once the average discharge current, 3.5 A in this case, is reached. The measured discharge profiles are nearly identical; however, the measured voltage difference is of the order of a few millivolts, a difference sufficient to lead to discrepancies on the order of the percent in the ESR.

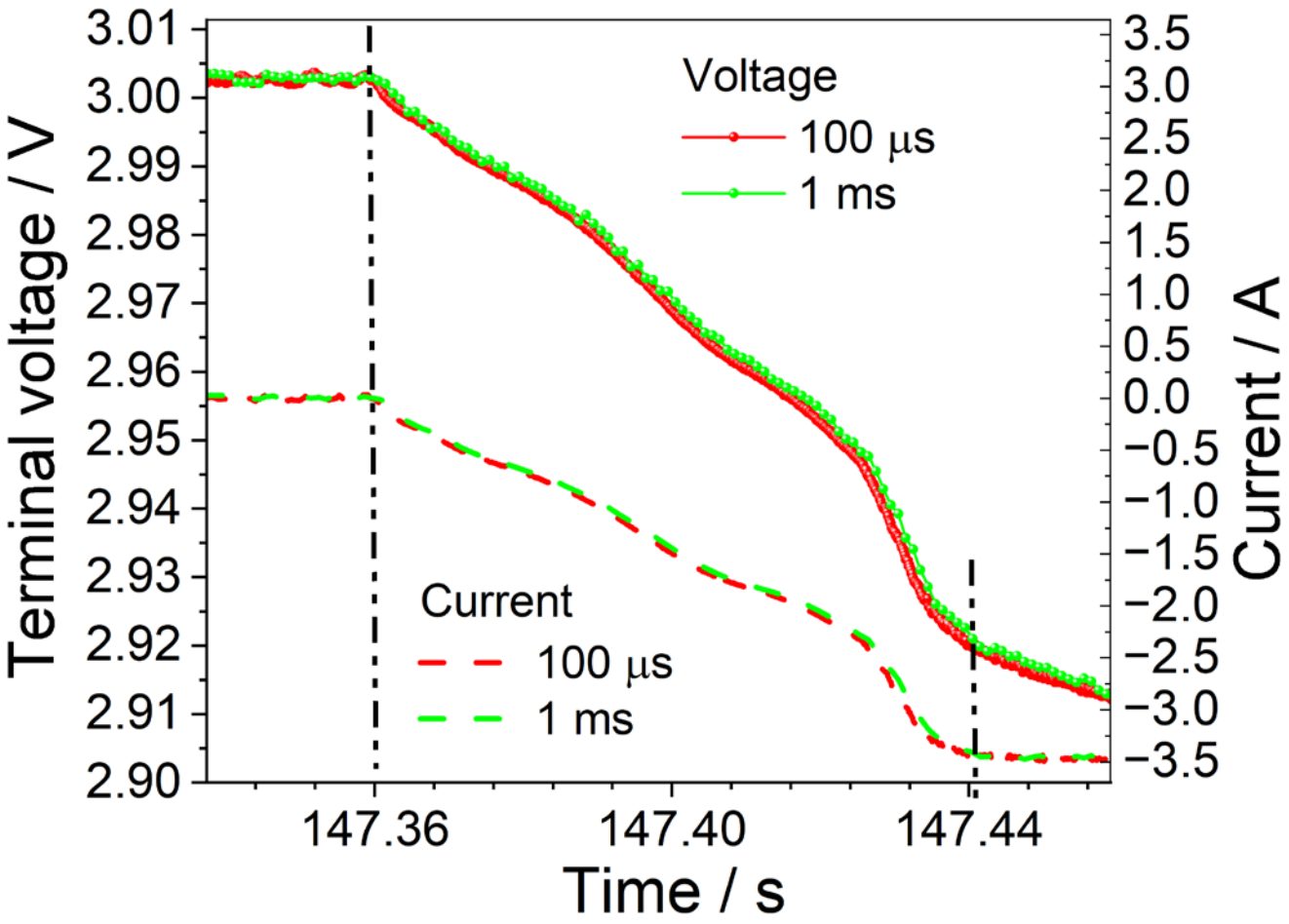

**Fig. 8.** A discharge cycle for ESR measurement on a 25 F SC, using two different SFs: 1 kHz (with a 1 ms sampling interval) and 10 kHz (with a 100 µs sampling interval).

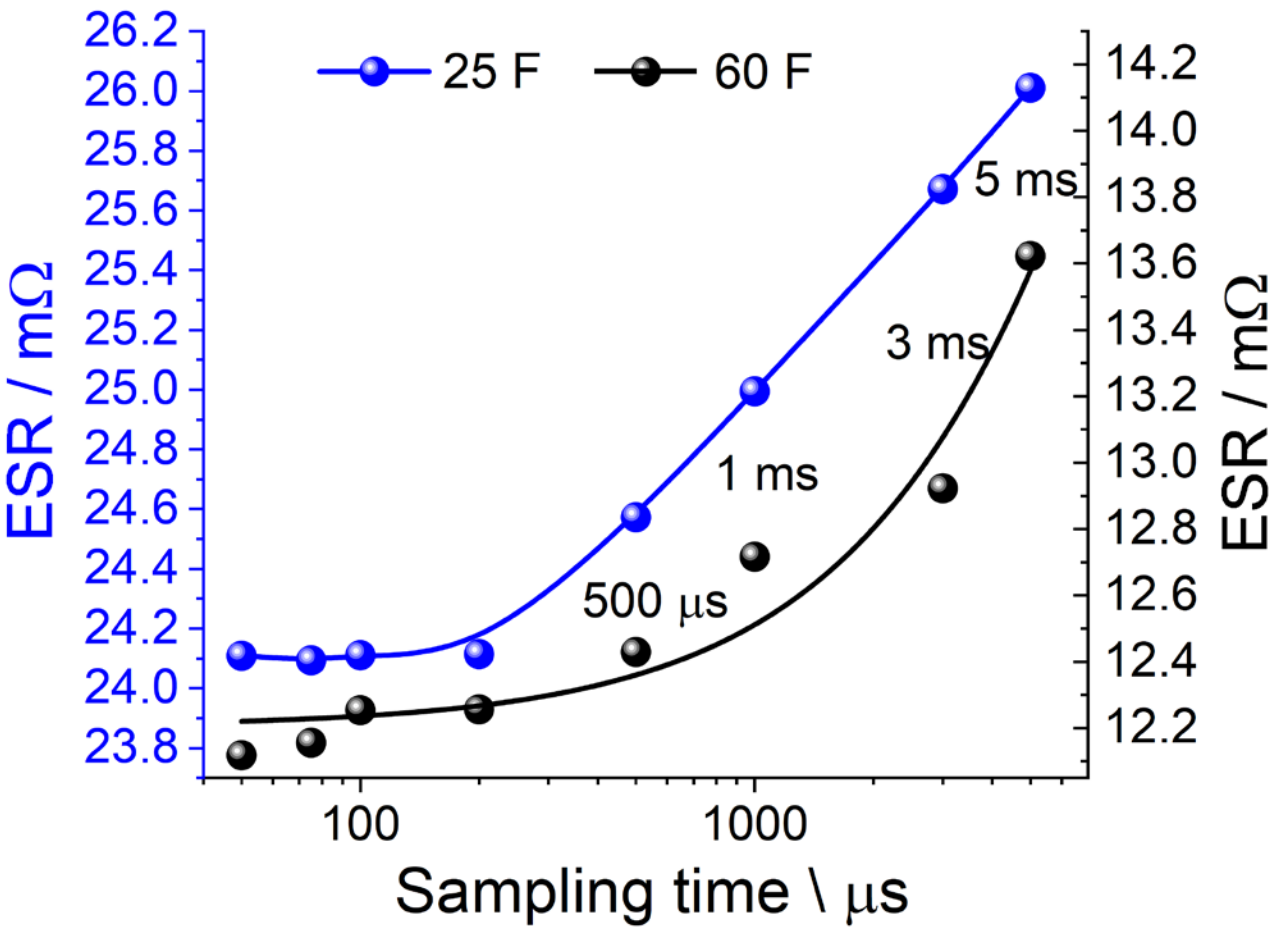

**Fig. 9.** ESR as a function of SF for the two SCs under consideration at INRiM. It can be observed that, in both cases, as sampling time decreases, a plateau is reached where the variation in ESR becomes limited.

Figure 9 shows the estimated ESR as a function of SF for the two SCs under consideration. It can be observed that, in both cases, as the SF increases, and the sampling interval consequently decreases, a plateau is reached where the variation in ESR becomes limited. Below 200 μs, considering as a reference the value at 10 kHz, the variation is less than 0.02 % for the 25 F unit and about 1 % for the 60 F unit.

This suggests that a SF of at least 5 kHz is advisable for this type of acquisition, for the procedure and configuration here described.

## Influence of the Dynamic Response of the Source Measure Unit

At VSL for a similar task on a 25 F SC a Source Measure Unit (SMU) has been utilized. The SMU configuration supports sampling intervals down to approximately 2 μs and has a specified load recovery time of less than 50 μs.

Figure 10 shows the voltage and current profiles recorded during the transition from "source" to "sink" mode, with a sampling interval of 100 μs. Under these measurement conditions, the observed transient lasts less than approximately 1 ms. In the system described above, the ITECH two-quadrant generator is slow and takes 80 ms to complete the SC discharge transient. On the other hand, unlike in this case, no voltage rebounds are observed. The response recorded by the measurement systems does not independently define the load recovery time of the ITECH or of the SMU, nor does it quantify its specific contribution to the ESR measurement. Consequently, the acquisition settings and SF used to evaluate $\Delta U$ and $\Delta I$ must be selected by taking into account both the observed transient and the ESR extraction procedure.

It is necessary to assess the instrument's settling behavior and the synchronization between voltage and current in order to distinguish instrumental effects from the intrinsic response of the SC. Regarding measurements of capacitance, energy, and efficiency, which are evaluated over longer time intervals, the relative contribution of this brief transient is expected to be negligible.

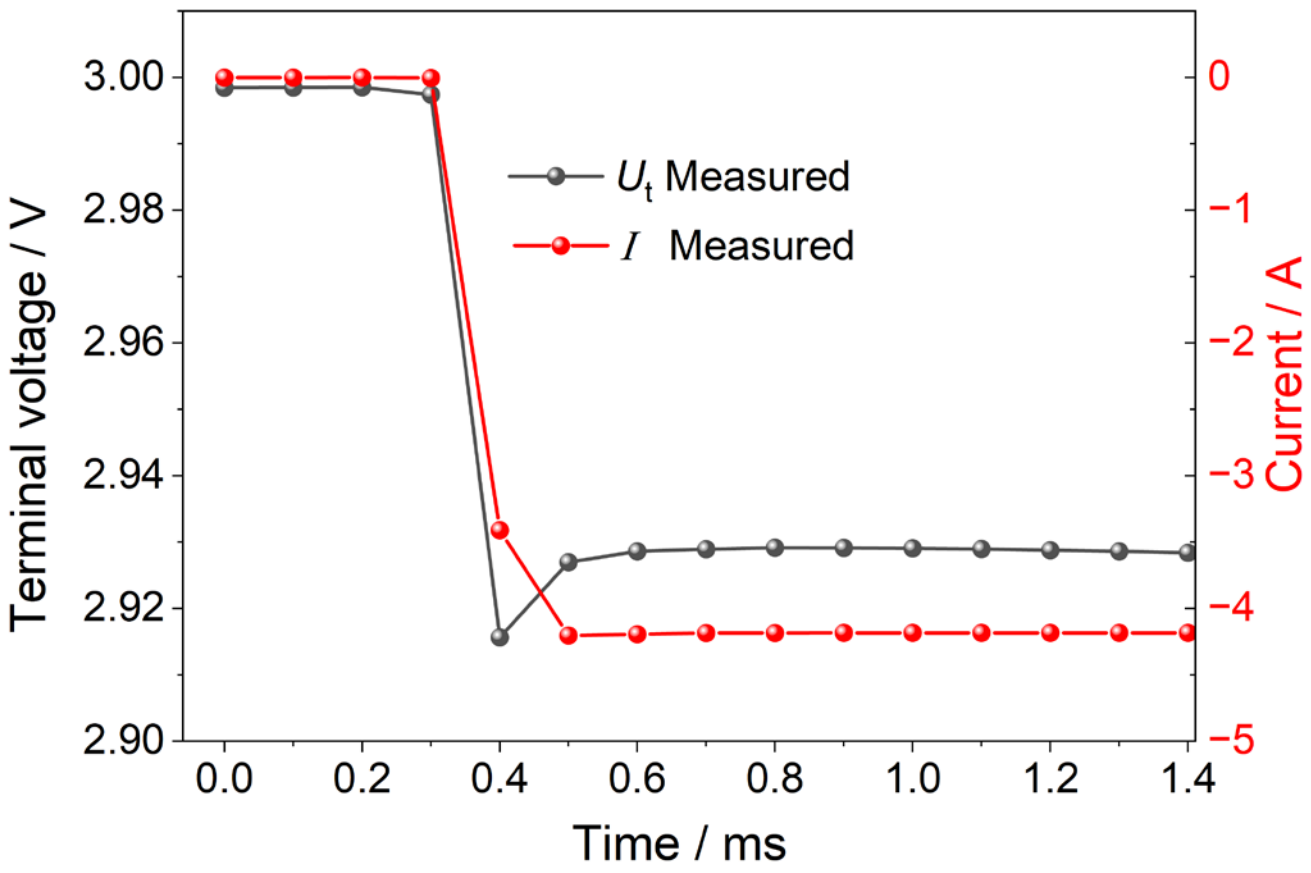

**Fig. 10**. Voltage and current signals recorded by the VSL SC measurement system during the transition of the SMU from source mode to sink mode. The sampling interval is 0.1 ms, allowing the sub-millisecond transient behavior associated with the switching event to be observed.

### *C. Sense contact positioning for long SC's terminals*

Given the low ESR of SCs, it is crucial to make an adequate four-wire (Kelvin) arrangement of the current and voltage connections in the ESR determination. In case of long SC terminals, the ESR value is influenced by the position of the voltage sense contacts [18], since the four-wire connection excludes only the current path outside the sense points. To study this effect, a specific setup was realized at the University of Twente with a 60 F, 3.0 V EDLC. The SC was connected through a matched pair of 1.5 mm - thick, L-shaped copper busbars. On one face of each busbar, the SC lead is clamped in a groove at the Reference Sense Position (RSP) by an M3 screw; the voltage-sense terminals are mounted on the opposite face, directly on the copper (see Fig. 11). The current-injection point was fixed at the busbar top, and only the voltage-sense location was changed in the experiments. The sense locations were placed at positions RSP, SP10 (10 mm from RSP) and SP15 (15 mm from RSP). A fourth configuration uses the same position as SP15 but with a slot in the copper busbar (SP15-SL). For each configuration, the connection was made three times and for each connection three measurements were performed. For every mounting, the DC ESR was determined first with a Rohde & Schwarz NGU401 from the voltage step at the current reversal from + 5 A to − 5 A, according to (14), and then by EIS with a Gamry Interface 1010E. The EIS measurements are performed from 10 kHz to 0.1 Hz, with 100 $mA_{rms}$ AC-current excitation, after charging to 3.0 V followed by a 30 min open-circuit rest (≈ 2.80 V). In the DC method, the post-reversal voltage was taken once the current reached − 5 A, i.e., within 2 ms (sampling interval 1 ms), without the extended delay at the start of the current discharge seen in Fig. 7. The EIS ESR is taken as the high-frequency real-axis intercept, that is $\mathrm{Re}(Z)$ at the point where $\mathrm{Im}(Z) = 0$. This typically occurs at a frequency around 1 kHz. Table I shows the results of the experiments; the expanded uncertainty ($k = 2$), including the effect of remounting, is approximately 0.1 mΩ for the EIS - based ESR value and 0.2 mΩ for DC ESR value.

In both methods, all three sense locations show a higher ESR than RSP (Table I): + 0.08 to + 0.10 mΩ in EIS and + 0.09 to + 0.12 mΩ in DC (≈ 1 %), whereas the differences among the remote positions (≤ 0.03 mΩ) are well below the uncertainty. Although each difference to RSP is of the order of the expanded uncertainty, its same sign and similar size with two different methods and instruments, also for SP10, which shares the busbar with RSP, support a genuine effect of the sense position.

The estimated penetration depth at the frequencies considered is 1.8 – 2.5 mm, larger than the busbar thickness, showing that the skin effect is negligible. A finite element simulation in COMSOL (see Fig. 11b) of the current and electric potential distribution in the copper busbars cannot alone explain the ESR variations observed from the measurements: the simulated differences are from + 0.9 to + 3.4 μΩ for the busbar pair, which is 30 – 100 times smaller than the measured differences. The modelling thus is only in qualitative agreement with the measurement results, in direction and ordering (RSP < SP15-SL < SP10 < SP15), and not quantitative. This may be caused by the connection, which the model treats as ideal: RSP is the only sense position in the region where the current passes from the copper to the SC lead, and contact resistances of clamped connections are of the order of tens of $\mu\Omega$, depending on contact pressure and surface condition [19], [20], i.e., the same order as the measured differences ($\approx 40 – 60\ \mu\Omega$ per busbar).

Overall, in the case of long SC terminals, the results show that a four-wire (or Kelvin) connection does not fully eliminate the sensitivity of the SC ESR value to the voltage-sensing location and the current path geometry: in the special SC fixture used in this study, the sense position relative to the current-transfer region changed the ESR by about 1 %, far more than predicted for the bulk copper alone.

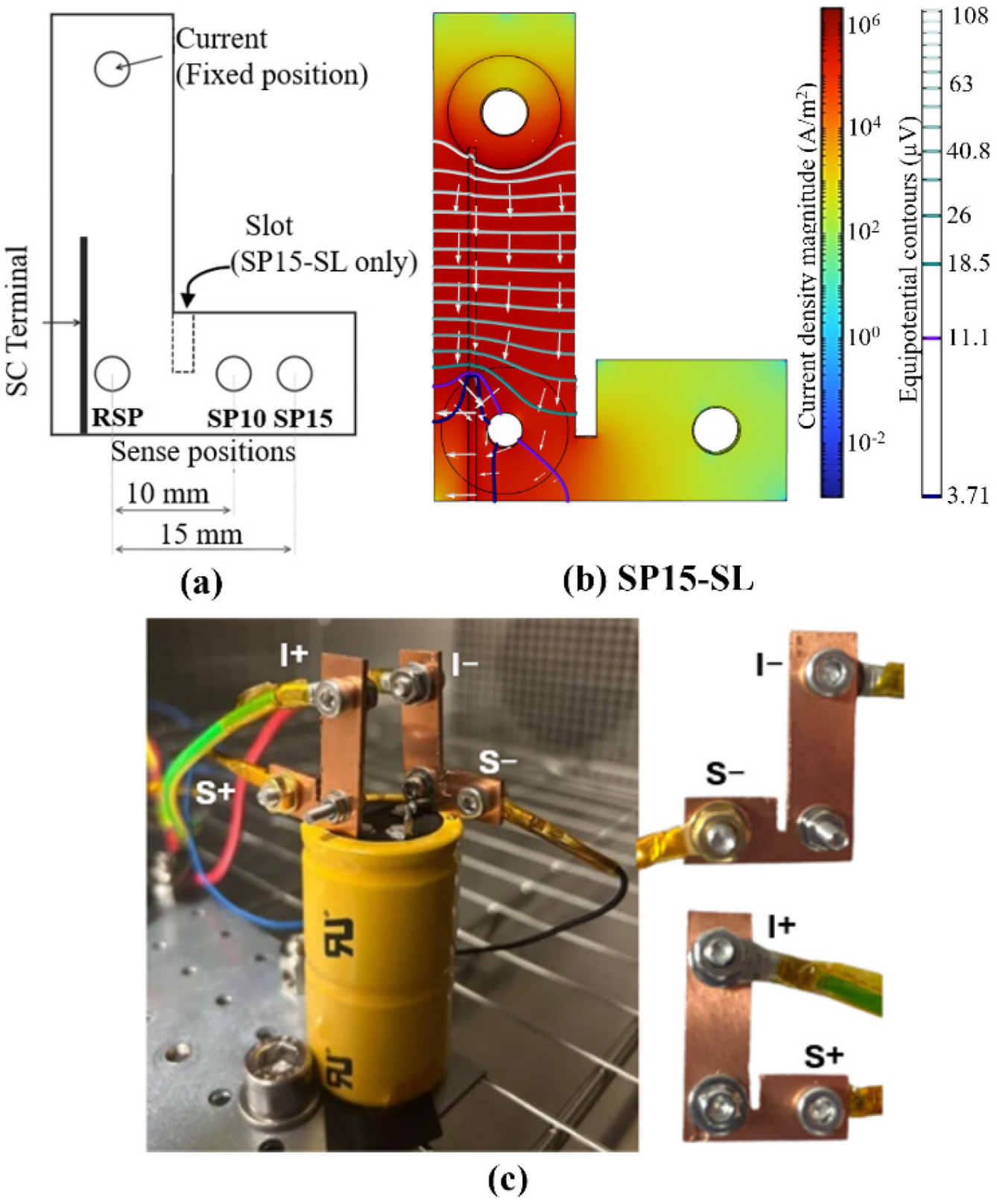

**Fig. 11.** (a) SC busbar geometry with fixed (top) current position, SC terminal and voltage-sense positions (RSP, SP10 and SP15); the slot is present only in the SP15-SL configuration. (b) Simulated current-density magnitude (color), equipotential contours and current-density vectors at 5 A DC for the SP15-SL busbar. (c) Measurement set-up in the SP15-SL configuration with the SC, the busbar pair and the current (I+, I−) and voltage-sense (S+, S−) connections; right: top views of the two busbars.

Furthermore, in all four configurations, the DC ESR is higher than the EIS ESR by an essentially constant value of around 0.80 $m\Omega$, about 3 – 4 times the combined uncertainty and independent of the sense position (Table I). It is known that in the porous SC electrodes, Re(Z) increases with decreasing frequency (Sec. II-D). To quantify this, a measured RSP spectrum was fitted with a distribution of relaxation times, i.e., a series R and L and 80 series-connected parallel-RC elements with time constants logarithmically spaced from 1 μs to 1 ks (non-negative least squares, 0.3 % RMS deviation). The voltage response of this model to the ± 5 A current reversal, evaluated 2 ms after the start of the reversal as in the DC measurement, gives an ESR of 8.0 $m\Omega$ for a 2 ms linear current ramp and 8.3 $m\Omega$ for an ideal step, close to the 8.34 $m\Omega$ DC ESR of RSP. Most of the difference is thus explained by the frequency/time dependence of the SC impedance [21].

In conclusion, achieving reproducible ESR values requires explicit specification of the current and voltage contact points. The test results shown here indicate that simply using a four-wire connection without carefully defining the measurement geometry is insufficient. A further important finding is that the SC ESR is frequency dependent, reflecting the (complex) inner processes of EDLC.

**Table I.** Mean ESR per voltage sense configuration measured by EIS (Re(Z) at Im(Z) = 0) and DC (GCD), their difference, and the differences relative to the RSP voltage sense point for both methods (ΔESR) and for the simulated bulk-copper transfer resistance of the busbar pair ($\Delta R_{sim}$, COMSOL). Differences are calculated from the unrounded means. Expanded uncertainties ($k = 2$) are ≈ 0.1 mΩ (EIS) and ≈ 0.2 mΩ (DC).

| Config. | $ESR_{EIS}$ (mΩ) | $ESR_{DC}$ (mΩ) | $ESR_{DC} - ESR_{EIS}$ (mΩ) | $\Delta ESR_{EIS}$ (mΩ) | $\Delta ESR_{DC}$ (mΩ) | $\Delta R_{sim}$ (µΩ) |
| --- | --- | --- | --- | --- | --- | --- |
| RSP | 7.55 | 8.34 | 0.79 | – | – | – |
| SP10 | 7.64 | 8.44 | 0.80 | +0.09 | +0.11 | +3.3 |
| SP15 | 7.65 | 8.45 | 0.81 | +0.10 | +0.12 | +3.4 |
| SP15-SL | 7.63 | 8.42 | 0.79 | +0.08 | +0.09 | +0.9 |

### *D. Terminal stress, sample holder and temperature effect*

The quality of the electrical connection directly affects the SC ESR, as different mechanical stress and contact movement can change the ESR ohmic contribution, thus compromising repeatability and reproducibility. To ensure stability of the device under test, welded contacts and supports are commonly used. As already mentioned, ESR is commonly measured using a four-wire configuration which should exclude contributions external to the sensing points, under the conditions of the actual geometry (see Fig. 12 a). Another possibility is to avoid welded terminal using screw-type contacts (see Fig. 12 b). In this case the holder resistance must be previously assessed by short-circuiting the measurement terminals and using that to correct systematic errors. Both methods exhibit high reproducibility: the deviations estimated at LNE for the second method are below 0.2 % [22].

The SCs are usually placed in a climate chamber that provides constant temperature, essential for this type of measurement. This type of care is necessary to avoid any unwanted change in ESR related to conductivity changes in conductors (electrodes and electrolytes).

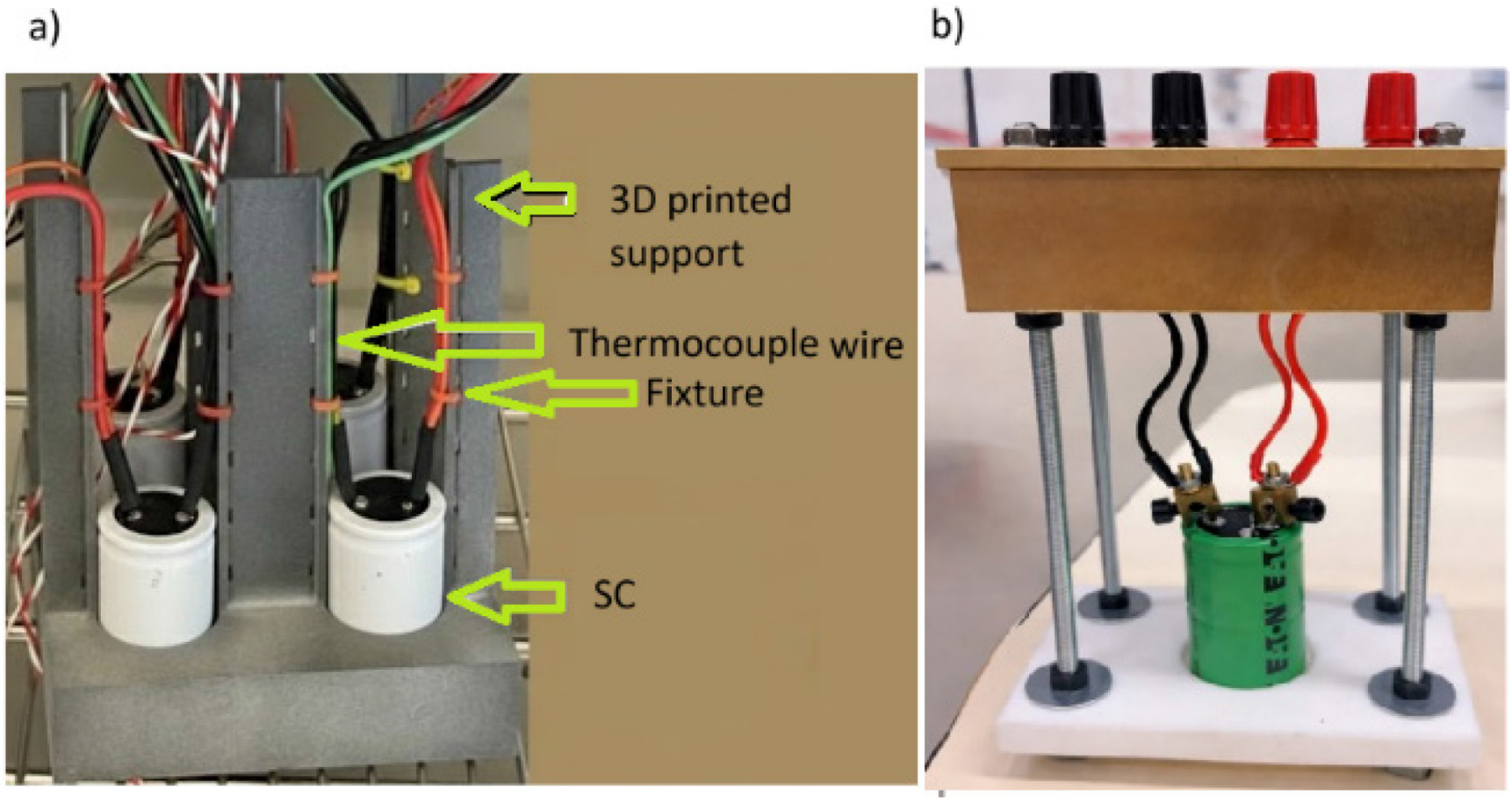

**Fig. 12** a) Sample holder realized at INRiM with a 3D printed support. Terminals are connected by a 4-terminal insertion using welded contacts. b) Sample holder realized at LNE with screw-type contacts. This approach requires a correction of the systematic error. In both cases measurements are performed in climatic chambers providing also electromagnetic shielding. Otherwise, a shielding enclosure is needed.

At the same time, closed temperature chambers serve as Faraday cages, providing magnetic shielding to avoid interference and electromagnetic noise, especially for EIS measurements.

Temperature stability is an essential requirement, as SCs exhibit significant variation in capacitance and ESR with temperature. The variation in ESR around room temperature can range from 0.2%/°C to 0.5%/°C, while the variation in capacitance can range from 0.05%/°C to 0.2%/°C [23], [24].

Measurements presented in this paper are performed at controlled temperature (23 ± 1) °C.

## IV. EIS RCL APPROXIMATION AND SOC DEPENDENCE

### *A. Some considerations about the RCL approximation*

In the frequency domain, the ECM for a capacitor is

$$\hat{Z}(\omega) = R + (i\omega C)^{-1} + i\omega L \tag{15}$$

where $f$ is the frequency and $\omega = 2\pi f$ is the angular frequency. $C$ is the pure capacitance, $R$ is the pure ohmic resistance and $L$ as the parasitic equivalent series inductance [8], [25].

In the most basic approach, they are constant and do not change with frequency or voltage. If the RC is replaced by a parallel connection (see Fig. 6), the complex impedance of the equivalent parallel network is

$$\hat{Z}_{Sum}(\omega) = \frac{1}{\sum_{n=1}^{N} \frac{i\omega\tau_n}{R_n(1 + i\omega\tau_n)}} + i\omega L \tag{16}$$

with $L$ which has typically an effect at frequencies above 10 kHz or so. Usually, the network is not described by handedly assigning values to $R_n$ and $C_n$ but finding a suitable distribution as for instance the one proposed by Havriliak-Negami (HN) [8], [26], [27].

Neglecting $L$, and considering the high-frequency limit in which $\omega\tau_n \gg 1$ for all relaxation branches that contribute significantly to the admittance, the capacitors behave approximately as short circuits. Consequently, the network impedance approaches parallel resistance

$$\hat{Z}_{Sum}(\omega) \approx \frac{1}{\sum_{n=1}^{N} R_n^{-1}} \tag{17}$$

For a sufficiently narrow relaxation-time distribution, the branch-specific condition may be represented approximately by $\omega\tau_{\text{eff}} \gg 1$, $\tau_{\text{eff}} = \sqrt{\frac{\sum_n C_n \tau_n^2}{C_{\text{sum}}}}$ denotes the capacitance-weighted effective relaxation time of the dominant relaxation process, let $\omega_0$ denote the angular frequency of the minimum of $| \hat{Z}_{\text{Sum}}(\omega) |$.

At the frequency of the minimum impedance region, the slower relaxation branches contribute only weakly to the capacitive response. The remaining high-frequency response is associated primarily with fast branches, i.e., branches with small $\tau_n$. If these branches have a limited cumulative capacitance weight in the adopted relaxation-time distribution, then $C_{\text{eff}}(\omega_0) \leq C_{\text{sum}}$. As a result of the $R_n$ distribution, the spectrum exhibits a nearly flat mid-frequency region with a slight negative slope, indicating a modest decrease in ESR as frequency increases. A first-order estimate of the angular frequency of the minimum impedance region, used here for ESR extraction, is obtained by balancing the inductive and effective capacitive reactance, $\omega_0 \approx [LC_{\text{eff}}(\omega_0)]^{-1/2}$. Under the preceding narrow-distribution approximation, for which $\omega_0\tau_{\text{eff}} \gg 1$, this frequency probes characteristic timescales of order $1/\omega_0 \ll \tau_{\text{eff}}$. In a current-step measurement, resolving processes associated with the impedance-minimum frequency requires a sampling interval substantially shorter than the corresponding characteristic timescale $1/\omega_0$.

In a broad-spectrum measurement, the inductance may have an effect at high frequencies, leading to an increase in the impedance and thus causing a bathtub-like shape of $\left|\hat{Z}_{Sum}(\omega)\right|$ [28], [29]. In such cases, the frequency-dependent ESR is extracted from the minimum region of the $\left|\hat{Z}_{Sum}(\omega)\right|$, i.e. at $\omega \approx \omega_0$, corresponding to the “bottom of the bathtub”. The impedance-magnitude minimum discussed here should be distinguished from the real-axis-intercept criterion used in Section III-C.

By the works of HN and Zorn it was demonstrated that HN function can be expressed as superposition of “elementary” Debye relaxations [27] [30]. Thus, the complex capacitance of a parallel network can be expressed as an integral or sum with

$$\hat{C}_{HN}(\omega) \approx \frac{C}{[1 + (i\omega\tau_0)^{\alpha}]^{\beta}} = \sum_{n}^{\infty} \frac{C g(\tau_{\mathrm{n}})}{1 + i\omega\tau_{\mathrm{n}}} \Delta\tau_n \tag{18}$$

where $C$ is the low-frequency capacitance, $\tau_0$ is the effective relaxation time, $\Delta\tau_n$ the relaxation time increment, $\alpha$ as well as $\beta$ the dimensionless HN form factors and $g(\tau_{\mathrm{n}})$ the HN distribution function.

The complex capacitance in (18) yields the following impedance model, including the series inductance:

$$\hat{Z}_{\mathrm{HN}}(\omega) = \frac{1}{i\omega\hat{C}_{\mathrm{HN}}(\omega)} + i\omega L \tag{19}$$

The HN representation corresponds to a continuous parallel network of series $RC$ branches, each branch representing one Debye relaxation with time constant $\tau_n = R_n C_n$. Equations (18) and (19) relate the HN theory to the distributed network and allows numerical fitting to measured impedance spectra. Fitting parameters, reported in Table II, are $C$, $R$, $\alpha$, $\beta$, whereas $L$ is held fixed. The parameter $\tau_0$ is defined as $\tau_0 = RC$.

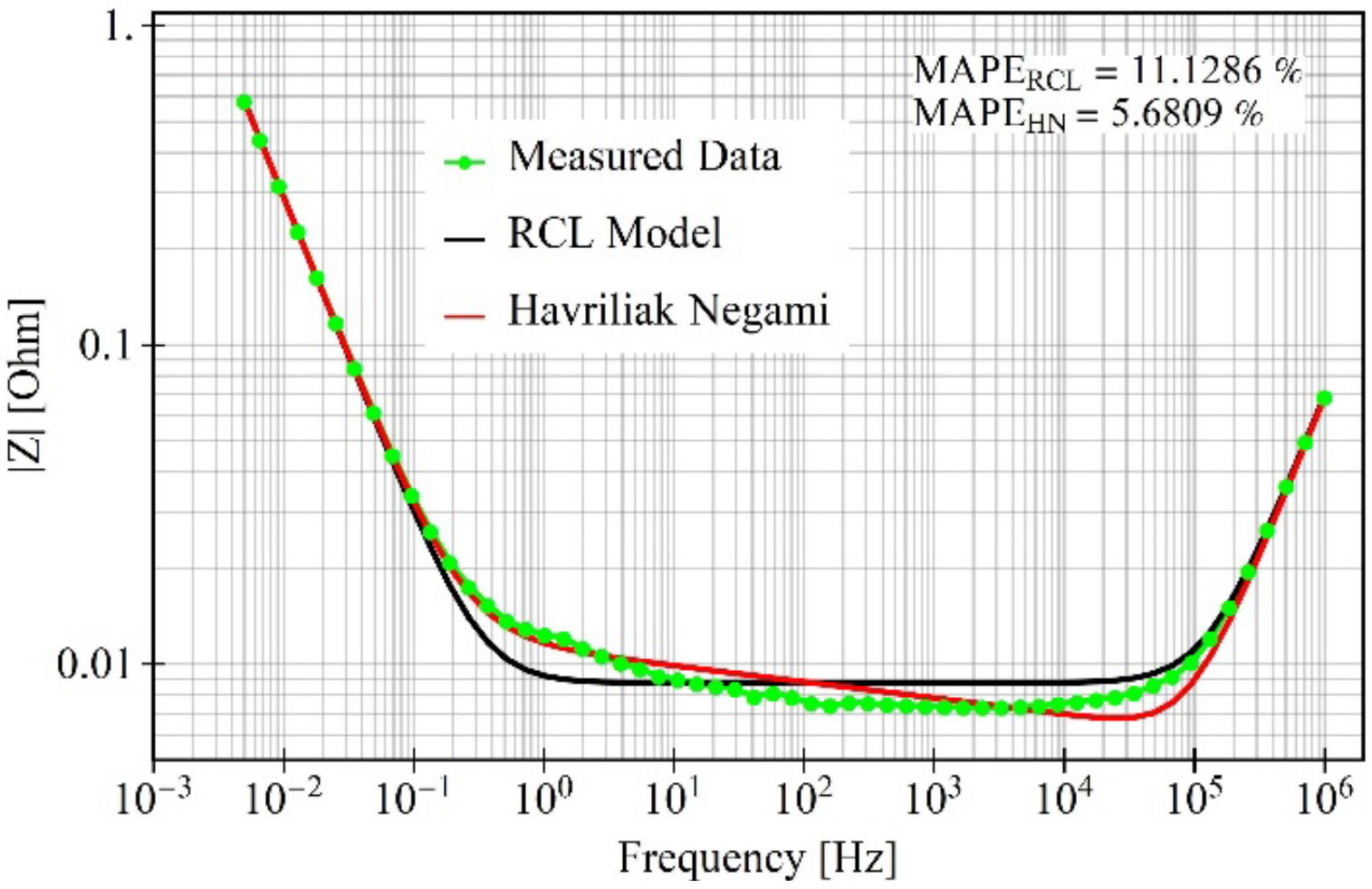

**Fig. 13.** Measured impedance spectrum of a 50 F EDLC as well as numerical fits based on the HN model as well as RCL model.

Figure 13 exemplifies that the impedance of 50 F EDLC can be described by the HN distribution and the RCL model. However, the HN model provides a better fit, as indicated by the Mean Absolute Percentage Error (MAPE) on $|Z|$; especially the slight increase in the impedance values in the mid-frequency region, which is dominated by the ESR, is much better captured by the HN than by the RCL model. The MAPE for the model assuming the HN distribution and the RCL are about 5.7 % and 11.1 %, respectively. Both model fits were implemented with the Mathematica 11.3 software using its Minimize Method, resulting in the fit parameters given in Table II while the inductance was set as a fixed parameter.

**Table II.** Identified HN model parameters

| Model | Parameter | Fitted value |
| --- | --- | --- |
| HN | R / Ω | 0.0119 |
| HN | C / F | 55.163 |
| HN | α / a.u. | 0.9511 |
| HN | β / a.u. | 0.9989 |
| RCL | R / Ω | 0.0087 |
| RCL | C / F | 54.951 |
| RCL, HN fix | L / H | $1.1\ 10^{-8}$ |

## *B. ESR dependence on SoC*

The EDL composition at the electrode-electrolyte interface strongly affects the performance of the device [31]. EDL can be modified by applying different voltage biases to change the SoC of the SC.

In this study we define the state of charge based on the voltage, as the actual charging voltage $V_{\mathrm{a}}$ with respect to the rated voltage $V_0$ of the SC as

$$\mathrm{SoC}\ \% = \frac{V_a}{V_0} \cdot 100 \tag{20}$$

The dependence of C and ESR on SC voltage is a documented intrinsic property of the EDLC technology and can be proved via the application of several experimental techniques and measurement procedures [32]- [35]. Here we briefly discuss the influence of SoC on ESR determination via two-electrodes EIS.

The effect of SoC is not uniform over the frequency range [33]. The spectrum of the same SC may remain unchanged in one frequency range and differ substantially in another.

Figure 14 illustrates this behavior on a 3.3 F cylindrical EDLC with $V_0 = 2.7$ V. Potentiostatic EIS is performed at 10 %, 50 % and 90 % of $V_0$, with 1 $\mathrm{mV_{rms}}$ excitation from 10 kHz to 0.1 Hz at 23 °C, using four-terminal connection. At 10 kHz, Re($Z$) decreases by 10 % passing from the lowest to the highest SoC. Over the same range, the high-frequency arc grows (inset of Fig. 14 a) with maximum -Im($Z$) rising from 10.7 mΩ to 18.3 mΩ. These opposite changes cancel each other out around 1 kHz, where the difference in Re($Z$) across the three SoC levels is lower than 5 %. Below 1 kHz, the curves separate highlighting a strong influence of SoC on the measured spectra. The frequency-dependent differences in Re($Z$) are further highlighted in the Fig. 14 b), where the grey area between 1 Hz and 1 kHz emphasizes the different resistive contributions at intermediate frequencies.

These results highlight that the ESR value depends both on the measurement frequency (as already found in Section III C), and therefore on the time scale probed, and on the SoC of the device. Thus, in addition to the sampling time already discussed, the SoC represents a further parameter that must be considered when defining and comparing ESR measurements.

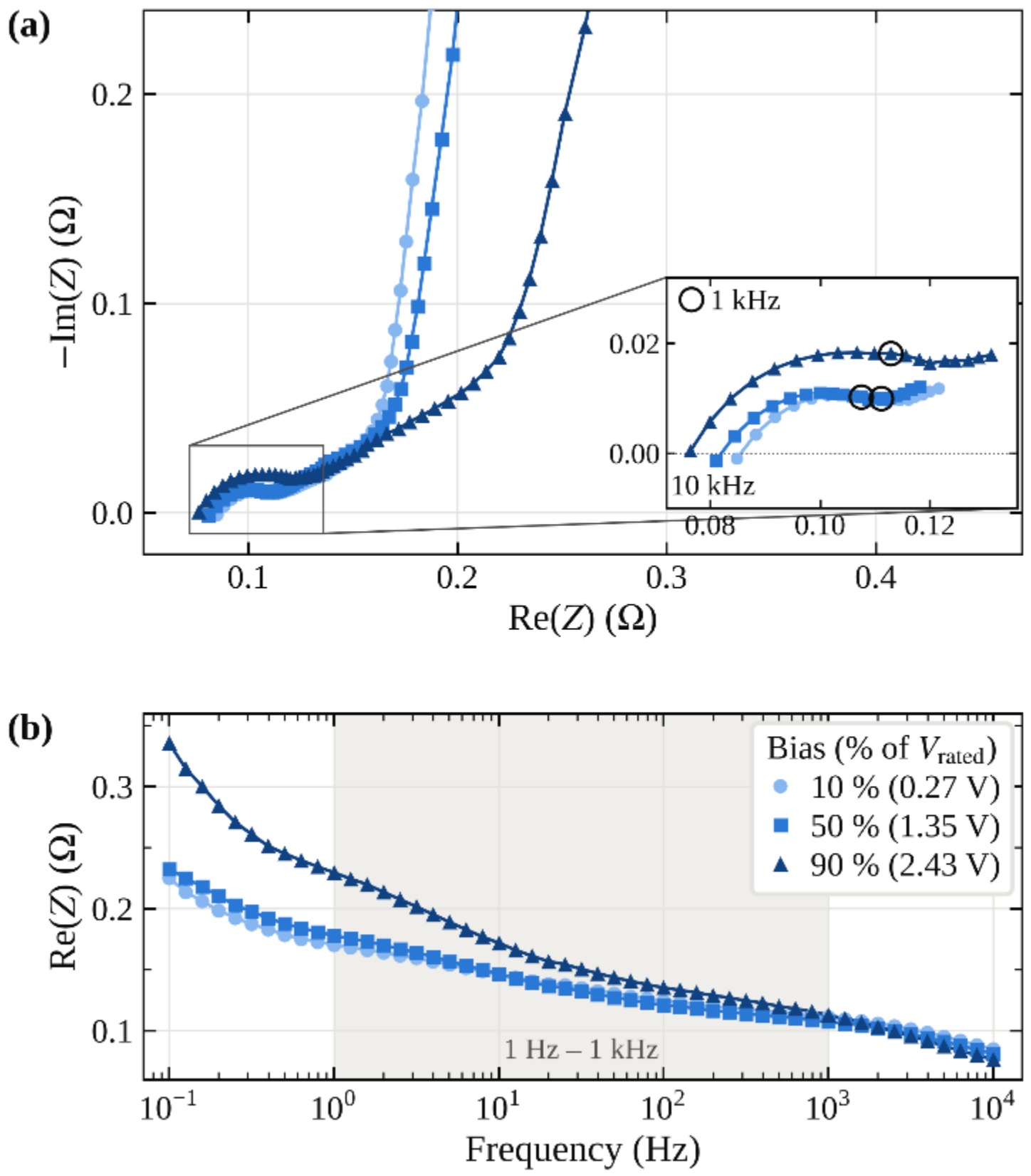

**Fig. 14**. Potentiostatic EIS of a 3.3 F cylindrical EDLC ($V_0$ = 2.7 V) at 10 %, 50 % and 90 % of $V_0$ (1 $mV_{rms}$, 10 kHz – 0.1 Hz, 23 °C). (a) Nyquist plot. The inset enlarges the high-frequency region, and open circles mark 1 kHz. (b) Re($Z$) versus frequency. The grey area marks 1 Hz–1 kHz.

# V CONCLUSION

This study examined ESR determination in EDLCs from a metrological perspective, combining time-domain measurements, electrochemical impedance spectroscopy, and an assessment of practical measurement conditions. The results show that ESR values must be interpreted in relation to the measurement procedure and operating conditions. High repeatability within a given procedure does not ensure agreement between different methods or establish the validity of a purely ohmic interpretation.

In the time domain, the analysis identifies the finite duration of the current transition, and the associated capacitive voltage change as contributions that must be considered when interpreting the measured voltage drop. For the three investigated devices, accounting for the capacitive voltage change reduced the mean conventional ESR estimate by approximately 1.5% to 6.4% under the adopted measurement conditions

Automated transition detection provides a consistent basis for selecting the measurement interval, while the sampling experiments demonstrate the need to verify convergence for the specific generation and acquisition system. The connection study further shows that Kelvin sensing does not remove all sensitivity to contact placement and current-path geometry: changes of approximately 1 % were observed in the investigated fixture, exceeding the differences predicted by the bulk-copper model.

In the frequency domain, the Havriliak–Negami representation provided a better fit to the measured impedance magnitude than the simple RCL model for the investigated device. Measurements at different voltage biases also demonstrated that the influence of the operating state varies across the spectrum. These findings support reporting ESR together with its extraction criterion, measurement frequency or transition interval, voltage bias, temperature, and connection geometry.

The practical outcome is a basis for more reproducible ESR characterization and more meaningful comparisons between laboratories and measurement methods. Future work should extend the investigation to a broader range of devices, validate transition detection under overshoot and ringing, and use distributed models to relate time-domain estimates to frequency-domain measurements under matched conditions. Incorporating these effects into uncertainty budgets would support the development of harmonized procedures for ESR measurement and its use in device characterization and ageing assessment.

## ACKNOWLEDGEMENTS

This work was supported by the 23IND04 MetSuperCap “Metrology for static and dynamic characterization of supercapacitors” Project (https://www.metsupercap.eu/). This latter has received funding from the European Partnership on Metrology, co-financed from the Horizon Europe Research and Innovation Programme and by the Participating States. Views and opinions expressed are however those of the author(s) only and do not necessarily reflect those of the European Union or Euramet. Neither the European Union nor the granting authority can be held responsible for them.

## APPENDIX

ESR is determined from the voltage and current changes across a discharge-current transition (Section II-B). The procedure combines derivative-based transition detection with separate start and stop criteria applied to the measured current.

### Transition detection

The measured current $i_m(t)$ is processed using a fourth-order Butterworth low-pass filter applied in both directions (filtfilt). The design cutoff frequency, typically 60–100 Hz, is selected according to the sampling rate, noise and transition characteristics. Negative peaks in the filtered-current derivative are retained when

$$-\frac{di_f}{dt}(t_p) \geq k_p D_{\max}$$

where $D_{\max}$ is the maximum negative-derivative magnitude over the record. The user adapts the threshold $k_p$ and the peak-selection sequence to the supercapacitor and measurement protocol, verifying that retained peaks correspond to discharge after the constant-voltage phase. The same settings are then applied across equivalent cycles.

### Reference levels and endpoint selection

For each selected peak at $t_p$, reference intervals are defined as

$$\mathcal{W}_{\text{pre}} = [t_p - T_t, t_p - T_{\min}]$$

$$\mathcal{W}_{\text{post}} = [t_p + T_{\min}, t_p + T_t]$$

The parameters $0 < T_{\min} < T_t$ are chosen to exclude the transition and neighboring events while capturing approximately steady current levels. For each interval $q \in \{\text{pre}, \text{post}\}$, the unfiltered current provides

$$\bar{i}_q = \text{mean}_{t \in \mathcal{W}_q} i_m(t), \qquad \Delta i_{q,\text{max}} = \max_{t \in \mathcal{W}_q} \left| i_m(t) - \bar{i}_q \right|$$

Within $\left[ t_p - T_t, t_p \right]$, the first sample satisfying

$$\left| i_m(t) - \bar{i}_{\text{pre}} \right| \geq 1.2 \, \Delta i_{\text{pre,max}}$$

identifies departure from the initial level. The start point is placed two samples earlier, corresponding to $2/f_s$ for uniform sampling.

The stop point is the first sample within $\left[ t_p, t_p + T_t \right]$ satisfying

$$\left| i_m(t) - \bar{i}_{\text{post}} \right| \leq 0.1 \, \Delta i_{\text{post,max}}$$

The coefficients 1.2 and 0.1 remain fixed, while the absolute thresholds adapt to each cycle’s measured fluctuations. ESR is calculated using the unfiltered voltage and current samples at the selected endpoints; reference means serve only for endpoint identification. Transitions with missing reference intervals or undetected endpoints are excluded and flagged.

**Advantages and limitations**

Derivative-based detection, reference averaging and fluctuation-dependent thresholds reduce manual intervention and support repeatable processing. Forward–reverse filtering avoids phase delay, although smoothing can affect derivative peaks. The cutoff frequency, derivative threshold, peak-selection rule and reference intervals should therefore be checked against the waveforms and reported.

The stop criterion identifies the first entry into the tolerance band, rather than sustained settling. Overshoot or ringing requires additional validation, potentially including a minimum residence time within a suitable band.